%% file: main.tex
\documentclass{article}
\usepackage{iclr2027_conference,times}
\iclrfinaltrue
\input{math_commands.tex}

\usepackage{hyperref}
\usepackage{url}
\usepackage{booktabs}
\usepackage{float}
\usepackage{graphicx}
\usepackage{multirow}
\usepackage{wrapfig}
\usepackage[table]{xcolor}

\definecolor{recengramblue}{RGB}{225,238,250}

\title{Hierarchical Conditional Transition Memory for Generative Recommendation}

\author{{\bfseries Mingjia Yin$^{1}$ \quad Hao Wang$^{1}$ \quad Xinrui Miao$^{1}$} \\
{\bfseries Luankang Zhang$^{1}$ \quad Yawen Li$^{2}$ \quad Feijiang Li$^{3}$} \\
{\bfseries Peiwen Li$^{3}$ \quad Xin Li$^{1}$ \quad Enhong Chen$^{1}$} \\[10pt]
\normalfont\small $^{1}$University of Science and Technology of China \\
\normalfont\small $^{2}$Beijing University of Posts and Telecommunications \\
\normalfont\small $^{3}$Shanxi University}

\begin{document}

\maketitle
\lhead{}

\begin{abstract}
\input{content/0.abstract.tex}
\end{abstract}

\input{content/1.introduction.tex}
\input{content/2.problem_setup.tex}
\input{content/3.empirical_motivation.tex}
\input{content/3.method.tex}
\input{content/4.experimental_setup.tex}
\input{content/5.results.tex}
\input{content/6.analysis.tex}
\input{content/7.related_work.tex}
\input{content/8.conclusion.tex}

\section*{AI Use Statement}
We used generative AI tools, including OpenAI Codex, for the following tasks
with required disclosure: proposing and refining hypotheses; designing and
providing feedback on research methodology and experiments; implementing
methods and evaluation code; and interpreting experimental results. We also
used these tools for recommended-disclosure tasks, including creating and
editing software code and scientific figures, summarizing existing literature,
brainstorming, and drafting and editing the manuscript. The remaining
required-disclosure subtasks, including synthetic-data generation, translation,
qualitative data analysis, and proof assistance, were not applicable to this
work.

All AI-assisted code was inspected and executed as part of the reported
experimental pipeline. Numerical results were extracted from recorded
evaluation artifacts and checked against their source files. The authors
reviewed all AI-assisted text, equations, implementation descriptions,
analyses, citations, and claims, and take responsibility for the final content
of this submission.

\section*{Reproducibility Statement}
The appendix provides dataset accounting, memory addressing and
fusion details, branch-specific settings, and the training and evaluation
protocol. All method comparisons use fixed data splits and report results on
the held-out test set.

\bibliographystyle{iclr2027_conference}
\bibliography{iclr2027_conference}

\input{content/appendix.tex}

\end{document}

%% file: math_commands.tex
\usepackage{amsmath,amsfonts,bm}

\def\secref#1{section~\ref{#1}}

\def\eqref#1{equation~\ref{#1}}

\def\1{\bm{1}}

\DeclareMathAlphabet{\mathsfit}{\encodingdefault}{\sfdefault}{m}{sl}
\SetMathAlphabet{\mathsfit}{bold}{\encodingdefault}{\sfdefault}{bx}{n}



%% file: content/0.abstract.tex
Generative recommendation (GR) with Semantic-ID (SID) represents each item as a short sequence of semantic tokens.
These tokens introduce dual-role dependencies: fine-grained token transitions capture reusable structures shared across instances, whereas next-item selection demands dynamic contextual inference over user history.
Standard dense Transformers entangle both roles within uniform computations, lacking an explicit retrieval pathway for recurrent structural patterns.
Our empirical investigation reveals that existing GR models fail to fully exploit such reusable transitions, hindering their representational capacity.
To address this, we propose Hierarchical Conditional Transition Memory (HCTM), which decouples generation into retrieval-augmented transition lookup and context-dependent preference inference.
HCTM integrates an encoder-side Item-Internal Token Memory with a decoder-side Prefix-Conditioned Transition Memory, fusing retrieved memories into hidden states via context-conditioned residual gating.
Extensive experiments across three benchmark datasets demonstrate that HCTM consistently outperforms competitive baselines.
In-depth analyses further confirm that the performance gains stem directly from selective transition retrieval, while the memory substantially accelerates training convergence.

%% file: content/1.introduction.tex
\section{Introduction}
Generative recommendation (GR) formulates next-item prediction as autoregressive sequence generation~\citep{geng2022recommendation,cui2022m6,rajput2023tiger}.
Instead of relying on atomic item identifiers, SID-based approaches represent each item as a compact sequence of discrete tokens encoding semantic features~\citep{rajput2023tiger,ju2025grid}.
This representation supports compositional generalization across items~\citep{singh2024semanticids,letter2024}.
Consequently, modeling SID sequences requires capturing hierarchical dependencies, both internally within individual items and sequentially across historical interactions.

Dependencies in SID-based recommendation serve fundamentally distinct roles during generation.
On one hand, structural regularities recur consistently across users and sequences, encompassing both intra-item token compositions and inter-item transition patterns.
Because these regularities are invariant, they can be shared across prediction instances.
On the other hand, the next item cannot be determined by static structures alone.
Conditioned on the user history and current decoding context, the model must dynamically disambiguate among plausible item candidates and weight contextual signals accordingly~\citep{kang2018sasrec,sun2019bert4rec}.
Consequently, an effective generative recommender necessitates both structure-aligned retrieval and context-dependent inference.

Transformers~\citep{vaswani2017attention} have been widely adopted in generative recommendation due to their exceptional capacity for contextual computation.
However, standard Transformer architectures do not expose an explicit lookup primitive for reusable patterns~\citep{cheng2026engram}.
In generative recommendation, this architectural constraint entangles reusable structural regularities and dynamic, context-dependent preference signals within identical dense computations.
Consequently, the model is burdened with reconstructing invariant structures from scratch while simultaneously inferring which candidate aligns with historical signals and the current generation state.
These two processes follow fundamentally divergent paradigms.
Structural reuse relies on identifying previously observed SID structures and reliably retrieving their representations across instances.
Conversely, contextual inference requires adaptation to personalized user states and evolving generation contexts.
Conflating both operations within shared representations forces structural memorization and contextual inference to compete for the same representational capacity.

Recently, memory-augmented sequence modeling~\citep{cheng2026engram,zhou2026tensorizing,zheng2026lngram} has emerged as a compelling paradigm that augments Transformer architectures with conditional memory, introducing an explicit lookup pathway for recurrent structural patterns.
By conditioning on token prefixes as addressing keys, it decouples pattern retrieval from dense computation, allowing models to reuse previously observed structures with high efficiency.
Despite its effectiveness in language modeling, directly adapting such conditional memory to Semantic-ID-based recommendation faces a fundamental challenge in structural granularity and context conditioning.
While standard conditional memory treats sequences as flat token n-grams, Semantic-ID sequences inherently exhibit a hierarchical dichotomy: tightly-coupled intra-item compositions versus open-ended, user-dependent inter-item transitions.
Crucially, observed transition patterns cannot be deterministically replayed; they present multiple plausible continuations that must be selectively filtered and dynamically disambiguated against the user's historical signals.
Therefore, an effective memory mechanism for generative recommendation must transcend flat prefix matching by hierarchically organizing transition patterns and conditioning their retrieval on dynamic user states.

Motivated by these challenges, we conduct an empirical study to investigate reusable transitions in SID-based recommendation.
Our investigation yields four key findings.
First, SID sequences exhibit pronounced transitions at dual scales—intra-item token transitions and inter-item transitions across consecutive items—demonstrating that recurrent patterns at both levels serve as viable memory entries.
Second, an explicit transition lookup conditioned solely on observed SID structures yields strong predictive signals for next-item prediction, confirming that addressed retrieval effectively complements dense computation.
Third, while dense Transformers capture the general frequency trend of repeated transitions, a noticeable performance gap persists for frequent transitions where explicit transition statistics provide highly reliable signals.
Fourth, a given transition prefix frequently maps to multiple valid successors, demonstrating that transition lookup alone is insufficient and that context-dependent inference is essential to disambiguate among those candidate paths.
Collectively, these findings motivate a conditional memory framework that augments generative recommendation with reusable structural signals while preserving dynamic contextual inference.

We propose \textbf{Hierarchical Conditional Transition Memory (HCTM)}, a structure-aligned conditional-memory framework for SID-based generative recommendation.
Specifically, an \textbf{Item-Internal Token Memory} captures recurring intra-item token patterns, while a \textbf{Prefix-Conditioned Transition Memory} retrieves successor-prefix predictive signals for candidate items.
Each memory component is seamlessly incorporated into the Transformer backbone via a context-conditioned residual gate.
This gating mechanism enables the model to dynamically blend retrieved structural signals with the user's ongoing interaction history and the current generation state.

Extensive experiments on three widely-adopted benchmarks demonstrate that HCTM consistently outperforms competitive baselines across all evaluation metrics.
Beyond accuracy gains, comprehensive diagnostic analyses elucidate the underlying mechanisms of HCTM from two critical perspectives.
First, fine-grained evaluations reveal that HCTM provides monotonically increasing benefits on recurring item transitions, successfully closing the performance gap on frequent patterns identified in our empirical study.
Second, training dynamic analyses demonstrate that explicitly decoupling transition retrieval significantly accelerates model convergence.
By relieving the Transformer backbone from memorizing invariant transitions via gradient descent, HCTM frees up critical representational capacity, thereby facilitating faster and more effective context-dependent inference.

%% file: content/2.problem_setup.tex
\section{Problem Formulation: Generative Recommendation}
Let $u \in \mathcal{U}$ denote a user and $\mathcal{H}_{u,<t} = (v_1, \ldots, v_{t-1})$ represent their chronological interaction history prior to step $t$.
Following the SID paradigm, each item $v_t$ is uniquely represented as a compact tuple of discrete semantic tokens~\citep{rajput2023tiger}:
\begin{equation}
    \mathbf{s}(v_t) = (s_{t,1}, s_{t,2}, s_{t,3}, s_{t,4}) = (c_{t,1}, c_{t,2}, c_{t,3}, d_t),
\end{equation}
where the first three components $c_{t,1:3}$ denote hierarchical quantized semantic codes, and $d_t$ is a deduplication suffix ensuring collision-free identification for items sharing identical codes~\citep{ju2025grid}.
We refer to the complete tuple $\mathbf{s}(v_t)$ as a \emph{semantic item} and each constituent element $s_{t,\ell}$ as a \emph{semantic token}.
Interaction sequences are flattened into a continuous stream of semantic tokens while strictly preserving item-level boundaries.

Conditioned on the historical interactions $\mathcal{H}_{u,<t}$, the generative recommender autoregressively predicts the target semantic item token by token~\citep{rajput2023tiger}:
\begin{equation}
    p(v_t \mid \mathcal{H}_{u,<t}) = \prod_{\ell=1}^{4} p\!\left(s_{t,\ell} \mid \mathcal{H}_{u,<t}, s_{t,<\ell}\right),
\end{equation}
where $s_{t,<\ell} = (s_{t,1}, \ldots, s_{t,\ell-1})$ denotes the prefix generated up to position $\ell$.
The backbone model is optimized end-to-end using the standard autoregressive cross-entropy loss over all target tokens.

%% file: content/3.empirical_motivation.tex
\section{Preliminary: Missing Memory Pathway in Dense Transformers}
\label{sec:motivation-transformer-memory}

Transformers serve as the standard backbone for generative recommendation owing to their capacity for modeling sequential interactions~\citep{vaswani2017attention,kang2018sasrec}.
However, standard architectures lack an explicit lookup primitive for recurrent patterns, conflating invariant structural regularities and dynamic context-dependent signals within identical dense computations~\citep{cheng2026engram}.
Rather than indexing recurring patterns from dedicated memory, the model repeatedly reconstructs them across layers, entangling structural knowledge with behavioral inference.
Recent language modeling works address this limitation via conditional memory; for instance, DeepSeek-Engram~\citep{cheng2026engram} retrieves pre-indexed representations via prefix addressing and injects them into hidden states.

Extending explicit memory to SID-based recommendation remains an open challenge.
Unlike classical recommenders that employ memory primarily for long-term user profiles~\citep{pi2019practice,pi2020search,wang2025leveraging}, retrieving reusable SID structures introduces unique non-determinism.
Specifically, unlike deterministic phrase completions in language, an identical SID prefix often branches into divergent item continuations conditioned on contextual signals.
To investigate whether explicit lookup benefits this setting, we conduct an empirical study in the following sections.

\section{An Empirical Study of SID Transition Patterns}
\label{sec:empirical-study}

This empirical study systematically investigates whether SID sequences contain reusable structural patterns suitable for explicit retrieval, and whether such retrieval fundamentally complements dense Transformer architectures.
Specifically, our analysis addresses four sequential research questions: (1) the empirical existence of recurrent transitions across different granularities; (2) the predictive efficacy of explicit transition lookup; (3) the extent to which standard dense Transformers successfully utilize these recurrent structures; and (4) the architectural reasons why static lookup alone cannot resolve exact next-item prediction.
For conciseness, we present representative diagnostic findings on the \emph{Toys} dataset in the main text, while providing comprehensive results for \emph{Beauty} and \emph{Sports} in Appendix~\ref{app:supplementary-experiments}.
Detailed experimental protocols are deferred to Appendix~\ref{app:analysis-protocols}.

\begin{wrapfigure}{r}{0.45\linewidth}
    \centering
    \vspace{-18pt}
    \includegraphics[width=\linewidth]{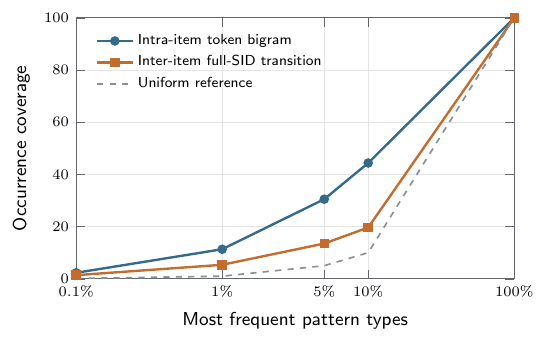}
    \vspace{-18pt}
    \caption{Cumulative occurrence coverage of frequency-ranked SID patterns in Toys.}
    \label{fig:pattern-frequency-concentration}
    \vspace{-8pt}
\end{wrapfigure}

\paragraph{SID sequences exhibit concentrated and reusable transition patterns.}\label{sec:motivation-reuse}
SID interaction sequences exhibit pronounced structural concentration amenable to explicit memory indexing.
On \emph{Toys}, we analyze two structural families: intra-item token bigrams and inter-item prefix transitions (source item prefix to target item).
As shown in Figure~\ref{fig:pattern-frequency-concentration}, the empirical distribution is heavily skewed: the top $5\%$ most frequent patterns cover $30.50\%$ of intra-item and $13.50\%$ of inter-item occurrences ($11.31\%$ and $5.35\%$ for the top $1\%$).
While confirming abundant structural reuse, high frequency alone does not ensure reliable predictive signals or effective Transformer utilization, motivating our subsequent analysis.

\begin{wrapfigure}{r}{0.43\linewidth}
    \centering
    \includegraphics[width=\linewidth]{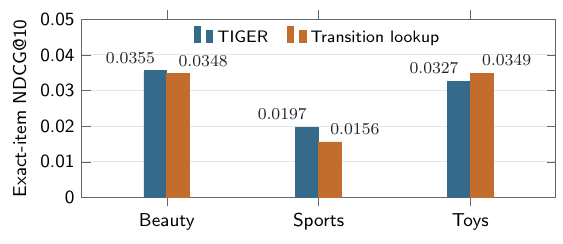}
    \vspace{-18pt}
    \caption{Exact-item NDCG@10 for TIGER and the full-SID transition lookup.}
    \label{fig:pattern-rule-vs-tiger}
\end{wrapfigure}

\paragraph{Explicit transition retrieval reveals predictive signals from SID structures.}
To evaluate whether explicit transitions provide informative priors, we compare TIGER~\citep{rajput2023tiger} against a non-parametric lookup based on training-set transition counts.
The lookup indexes the preceding item's SID to predict the next item autoregressively, acting as a parameter-free diagnostic for explicit structural signals.
As shown in Figure~\ref{fig:pattern-rule-vs-tiger}, the simple lookup achieves $\mathrm{NDCG}@10$ comparable to TIGER across \emph{Beauty}, \emph{Sports}, and \emph{Toys}, trading the lead between datasets.
This competitive performance demonstrates that recurrent SID transitions carry potent predictive signals directly extractable via explicit lookup, even without parameter learning or full historical context.

\begin{wrapfigure}{r}{0.47\linewidth}
    \centering
    \includegraphics[width=\linewidth]{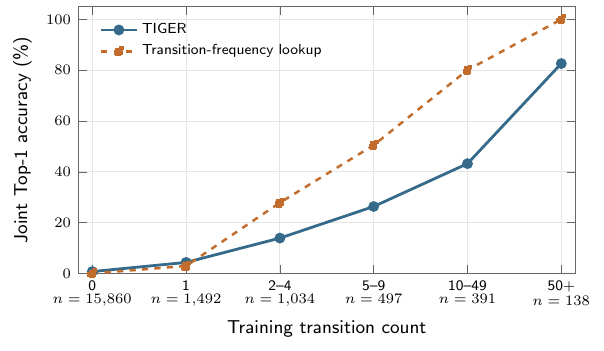}
    \vspace{-18pt}
    \caption{TIGER utilization of repeated transitions on \emph{Toys}.}
    \label{fig:transition-utilization}
\end{wrapfigure}

\paragraph{Dense Transformers capture but do not fully exploit reusable transition structures.}
To assess whether standard architectures exploit these recurrent patterns, we stratify test transitions by their training frequencies and evaluate teacher-forced next-item accuracy.
Across benchmarks, TIGER's accuracy scales monotonically with transition frequency and exhibits positive Spearman correlation with empirical probabilities (Appendix~\ref{app:transition-utilization-3ds}), confirming that self-attention partially internalizes frequency biases.
However, a marked performance gap remains between TIGER and the non-parametric lookup, widening substantially on frequent transitions where empirical counts provide strong predictive signals.
This shortfall shows that dense Transformers perceive transition patterns but lack the structural capacity to fully exploit high-confidence, recurrent transitions without explicit memory mechanisms.

\begin{wrapfigure}{r}{0.47\linewidth}
    \vspace{-18pt}
    \centering
    \includegraphics[width=\linewidth]{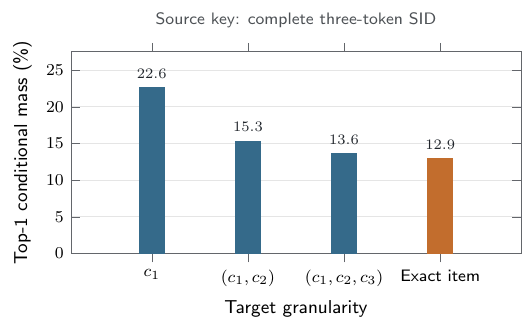}
    \vspace{-18pt}
    \caption{Conditional probability mass distribution of top candidate targets given the complete source SID on \emph{Toys}.}
    \label{fig:conditional-ambiguity}
\end{wrapfigure}

\paragraph{Pattern lookup alone is insufficient due to one-to-many transition ambiguity.}
\label{sec:motivation-ambiguity}
While explicit lookup provides plausible transition candidates, the source pattern cannot independently determine the exact successor item.
Conditioning training transitions on the complete source SID (Figure~\ref{fig:conditional-ambiguity}), the single most probable continuation accounts for merely $12.93\%$ of the conditional probability mass.
This reveals that the primary bottleneck is not a lack of pattern coverage, but the high entropy of one-to-many transition branches originating from a single source prefix.
Consequently, explicit lookup effectively circumscribes plausible structural candidates, leaving final disambiguation among branching paths to context-dependent inference over the broader interaction history.

\paragraph{Summary.}
While explicit transition lookup unlocks salient predictive signals from recurring patterns, it cannot independently resolve one-to-many continuation ambiguity.
These empirical insights underscore the necessity of a conditional memory architecture, which couples explicit structural retrieval with adaptive contextual inference to achieve robust next-item disambiguation.

%% file: content/3.method.tex
\section{Method}

\subsection{Overview}

We propose \textbf{Hierarchical Conditional Transition Memory (HCTM)}, a structure-aligned conditional memory framework for SID-based generative recommendation.
HCTM operates via two complementary memory pathways tailored to distinct structural granularities.
On the encoder side, the \textbf{Item-Internal Token Memory} retrieves representations for contiguous intra-item token patterns within observed histories (\secref{sec:method-token-memory}).
On the decoder side, the \textbf{Prefix-Conditioned Transition Memory} leverages the prefix of the most recently observed item to retrieve candidate prefixes for the target item and blends their learned representations (\secref{sec:method-transition-memory}).
Context-dependent gating networks dynamically regulate both memory signals (\secref{sec:method-gating}), which are seamlessly injected into the Transformer representations as hidden-state residuals (\secref{sec:method-integration}).
Detailed formulations of the causal attention masks and the end-to-end training objective are deferred to Appendix~\ref{app:causal-inputs-training}.

\begin{figure}[t]
\centering
\includegraphics[width=0.9\linewidth]{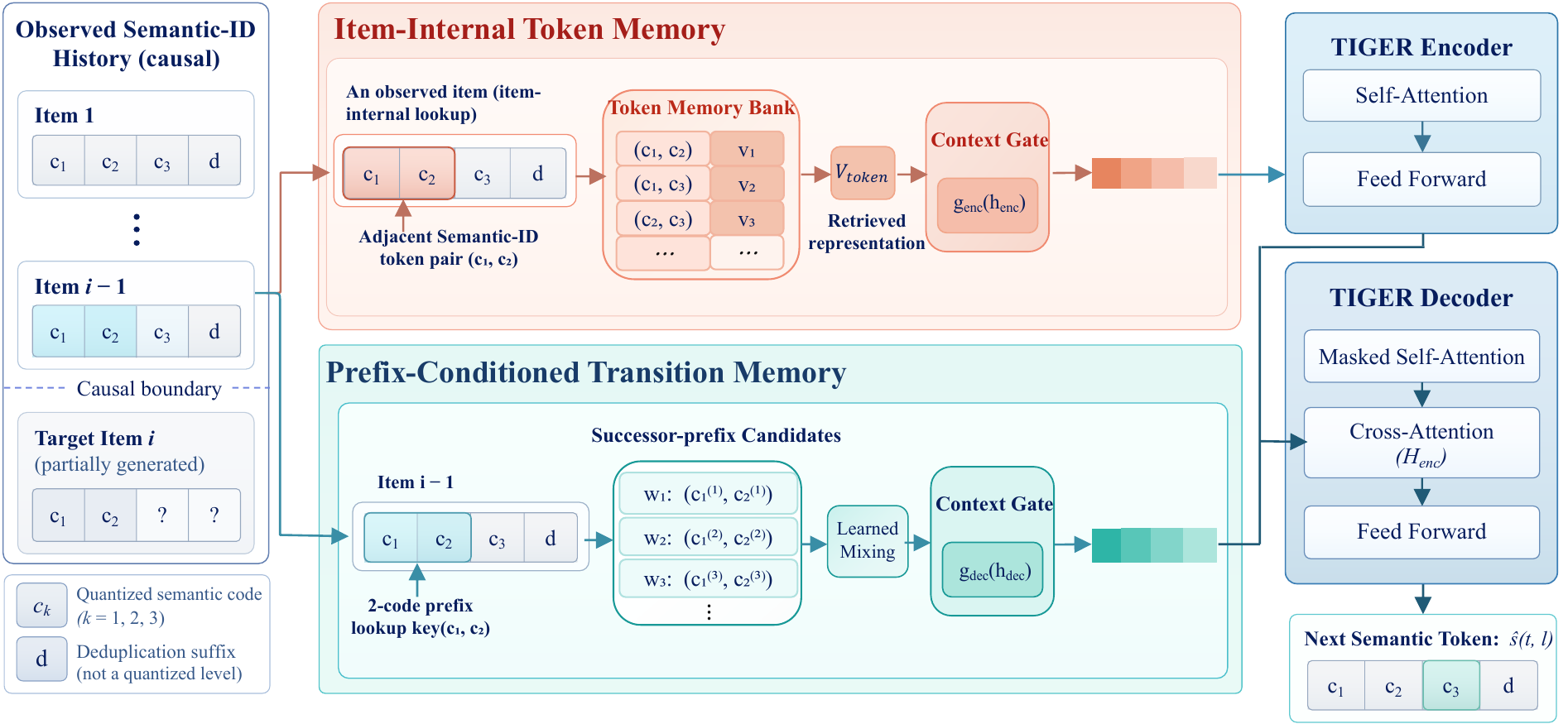}
\caption{HCTM: Dual memory pathways retrieve invariant structural representations and inter-item transition candidates from causally visible SID contexts, which are dynamically modulated via context-conditioned residual gates before merging into the Transformer hidden states.}
\label{fig:hctm-overview}
\end{figure}

\subsection{Item-Internal Token Memory}
\label{sec:method-token-memory}

SIDs possess strong hierarchical inductive biases~\citep{singh2024semanticids,ju2025grid}, where contiguous intra-item tokens form highly recurrent local patterns.
For a given semantic item $v_i$, let its token sequence be denoted as $\mathbf{s}(v_i) = (s_{i,1}, s_{i,2}, s_{i,3}, s_{i,4})$.
To explicitly index these recurring local structures, the encoder-side \textbf{Item-Internal Token Memory} establishes an addressed retrieval pathway over adjacent token pairs.
Specifically, for each internal token position $j \in \{2, 3, 4\}$, we construct a localized bigram address
$
    a^{\mathrm{tok}}_{i,j} = (s_{i,j-1}, s_{i,j}),
$
and retrieve the corresponding structural representation via:
$
    \mathbf{m}^{\mathrm{tok}}_{i,j} = \mathbf{V}_{\mathrm{tok}}\!\left[h(a^{\mathrm{tok}}_{i,j})\right],
$
where $h(\cdot)$ denotes a deterministic hashing function mapping the token tuple to a discrete slot index, and $\mathbf{V}_{\mathrm{tok}} \in \mathbb{R}^{B_{\mathrm{tok}} \times d}$ represents a trainable memory embedding table with $B_{\mathrm{tok}}$ slots.
The retrieved memory vector $\mathbf{m}^{\mathrm{tok}}_{i,j}$ is integrated into the corresponding encoder hidden state, offloading the burden of reconstructing recurring intra-item compositions from dense self-attention layers and enriching the context passed to the decoder.

\subsection{Prefix-Conditioned Transition Memory}
\label{sec:method-transition-memory}

While the Item-Internal Token Memory provides an addressed lookup pathway for static intra-item compositions, next-item generation introduces a distinct operational objective.
Specifically, the model must not only preserve observed historical structures, but also project how the current interaction context extrapolates into plausible successor items.
To satisfy this predictive requirement, we introduce the \textbf{Prefix-Conditioned Transition Memory}, which indexes observed transition structures to supply explicit predictive signals for upcoming token positions.

For a semantic item $v_i$, we define its structural prefix as the initial two-token tuple $p_i = (s_{i,1}, s_{i,2})$.
At each item transition boundary, the memory module is queried using the prefix of the preceding item $v_{i-1}$ as the addressing key $a_i = p_{i-1}$.
Conditioned on this key, the memory retrieves a candidate set of top-$K$ successor prefixes observed in the training corpus:
\begin{equation}
    \mathcal{C}(a_i) = \left\{\widehat{p}_i^{(j)}\right\}_{j=1}^{K}, \qquad \widehat{p}_i^{(j)} = \left(\hat{s}_{i,1}^{(j)}, \hat{s}_{i,2}^{(j)}\right).
\end{equation}
To map these discrete candidate prefixes into continuous latent space, each candidate $\widehat{p}_i^{(j)}$ is associated with a trainable embedding $\mathbf{e}_j^{(\ell)} \in \mathbb{R}^d$ corresponding to SID code level $\ell \in \{1, 2\}$.
The memory readout subsequently aggregates these candidate representations via a convex combination parameterized by non-negative normalized mixture weights $\pi_{a_i,j}$:
\begin{equation}
    \boldsymbol{\Delta}_{i,\ell} = \sum_{j=1}^{K} \pi_{a_i,j} \, \mathbf{e}_j^{(\ell)}, \qquad \text{where} \quad \sum_{j=1}^{K} \pi_{a_i,j} = 1.
\end{equation}
The aggregated residual vectors $\boldsymbol{\Delta}_{i,\ell}$ inject strong structural transition signals directly into the decoder representations, providing an explicit prior while preserving the Transformer's capacity to perform context-dependent inference over the full interaction history.

\subsection{Context-Conditioned Gating}
\label{sec:method-gating}

Retrieved patterns provide prior signals rather than deterministic predictions, whose utility depends on the current decoding context.
We therefore employ context-conditioned gating to dynamically modulate the injected memory representations.
Formally, for each memory branch $r \in \{\mathrm{tok}, \mathrm{trans}\}$ at step $t$, we compute:
\begin{equation}
    \mathbf{g}_{t,r} = \sigma\!\left(\mathbf{W}_r \mathbf{h}_t + \mathbf{b}_r\right), \qquad \widetilde{\mathbf{m}}_{t,r} = \mathbf{g}_{t,r} \odot \mathbf{m}_{t,r},
\end{equation}
where $\mathbf{h}_t$ is the current hidden state, $\mathbf{W}_r$ and $\mathbf{b}_r$ are branch-specific parameters, and $\odot$ denotes elementwise multiplication.
These decoupled gates allow the model to flexibly balance structural priors and dynamic contextual signals, leaving final disambiguation to the Transformer backbone.

\subsection{Residual Architecture Integration}
\label{sec:method-integration}

Generative recommendation models typically adopt an encoder--decoder backbone~\citep{rajput2023tiger}: the encoder processes user history, while the decoder autoregressively generates the target SID.
We structurally align each memory pathway with its functional stage.
The Item-Internal Token Memory injects intra-item structural representations into the encoder to enrich historical context, whereas the Prefix-Conditioned Transition Memory supplies successor priors to the decoder to guide next-item prediction.

To balance initial representation learning with final contextual projection, we inject each modulated memory as a residual addition after the first and last Transformer layers of its respective module:
\begin{equation}
    \mathbf{h}_t^{(\ell)} \leftarrow \mathbf{h}_t^{(\ell)} + \widetilde{\mathbf{m}}_{t,r}, \qquad \ell \in \{1, L\}.
\end{equation}
This dual-stage placement allows structural priors to directly participate in early encoding without bypassing late context-dependent inference.

%% file: content/4.experimental_setup.tex
\section{Experimental Setup}

\begin{table}[t]
\centering
\small
\caption{Recommendation performance across three datasets.
The best and second-best results are bolded and underlined, respectively.
$^{*}$ denotes statistically significant ($p < 0.05$, paired $t$-test).
Comprehensive evaluations across all metric cutoffs ($K \in \{5, 10\}$) are reported in Table~\ref{tab:full-test-metrics}.}
\label{tab:main-results}
\input{table/main_results.tex}
\end{table}

\subsection{Datasets and Evaluation Protocol}
We evaluate HCTM on three standard Amazon benchmarks: \emph{Beauty}, \emph{Sports}, and \emph{Toys}, adopting the standardized SID setups from GRID~\citep{ju2025grid}.\footnote{\url{https://github.com/snap-research/GRID}}
Items are represented by textual SIDs, with user sequences chronologically partitioned into training, validation, and test splits across all baselines (Appendix~\ref{app:dataset-statistics}).
Performance is measured by $\mathrm{NDCG}@K$, $\mathrm{HR}@K$, and $\mathrm{MRR}@K$ ($K \in \{5, 10\}$; Appendix~\ref{app:metric-definitions}).
For generative models, candidates are generated via prefix-tree-constrained beam search (beam width $50$) over valid items without negative sampling.
Checkpoints are chosen by validation $\mathrm{NDCG}@10$, with final metrics reported on held-out test sets.

\subsection{Compared Methods}
We evaluate baselines across three groups: (1) traditional sequential models (Caser, GRU4Rec, and SASRec); (2) generative recommendation frameworks, including TIGER~\citep{rajput2023tiger}, OneRec~\citep{zhou2025onerec}, and LETTER~\citep{letter2024}; and (3) architecture-side memory baselines, adapting DeepSeek-Engram~\citep{cheng2026engram} to TIGER via flat local-token lookup.
Unlike Engram's uniform adjacency indexing, HCTM hierarchically aligns memory retrieval with the stages of generative recommendation—reusing intra-item patterns during encoding and retrieving successor priors during decoding.
Detailed implementations are provided in Appendix~\ref{app:baseline-details}.

\subsection{Implementation Details}
All memory-augmented variants adopt the standard training protocol of the TIGER backbone.
HCTM indexes the Item-Internal Token Memory on the encoder and the Prefix-Conditioned Transition Memory on the decoder, injecting gated residuals after Layers~0 and~3 of each respective stack.
Identical placement and residual parameterizations are enforced across all memory-based baselines.
Further hyperparameters and training configurations are detailed in Appendix~\ref{app:implementation-details}.

%% file: table/main_results.tex
\setlength{\tabcolsep}{6pt}
\begin{tabular}{@{}l cccc cc@{}}
\toprule
\multirow{2}{*}{\textbf{Method}}
& \multicolumn{2}{c}{\textbf{Beauty}}
& \multicolumn{2}{c}{\textbf{Sports}}
& \multicolumn{2}{c}{\textbf{Toys}} \\
\cmidrule(lr){2-3}
\cmidrule(lr){4-5}
\cmidrule(lr){6-7}
& \textbf{NDCG@10} & \textbf{HR@10}
& \textbf{NDCG@10} & \textbf{HR@10}
& \textbf{NDCG@10} & \textbf{HR@10} \\
\midrule
\multicolumn{7}{@{}l}{\textbf{Traditional sequential baselines}} \\
Caser     & 0.0035 & 0.0071 & 0.0016 & 0.0036 & 0.0011 & 0.0024 \\
GRU4Rec   & 0.0102 & 0.0218 & 0.0072 & 0.0151 & 0.0080 & 0.0165 \\
SASRec    & 0.0283 & 0.0539 & 0.0153 & 0.0304 & \underline{0.0353} & \underline{0.0619} \\
\midrule
\multicolumn{7}{@{}l}{\textbf{Generative baselines}} \\
LETTER     & 0.0306 & 0.0551 & 0.0171 & 0.0323 & 0.0257 & 0.0488 \\
OneRec    & \underline{0.0363} & \underline{0.0658} & \underline{0.0201} & 0.0367 & 0.0320 & 0.0577 \\
TIGER     & 0.0355 & 0.0638 & 0.0197 & \underline{0.0370} & 0.0327 & 0.0605 \\
\midrule
\multicolumn{7}{@{}l}{\textbf{Memory augmented baselines}} \\
DeepSeek-Engram & 0.0301 & 0.0533 & 0.0164 & 0.0318 & 0.0320 & 0.0557 \\
\rowcolor{gray!10}
HCTM      & \textbf{0.0406}$^{*}$ & \textbf{0.0684}$^{*}$ & \textbf{0.0220}$^{*}$ & \textbf{0.0379} & \textbf{0.0404}$^{*}$ & \textbf{0.0698}$^{*}$ \\
\bottomrule
\end{tabular}

%% file: content/5.results.tex
\section{Results}

\subsection{Main Results}

Table~\ref{tab:main-results} reports test-set ranking results across the three
datasets. HCTM consistently improves over TIGER across all reported metrics.
These gains demonstrate the effectiveness of incorporating structure-aligned
conditional memory into generative recommendation. Item-Internal Token Memory captures
recurring token structures within observed Semantic Items. On the decoder
side, Prefix-Conditioned Transition Memory operates at the item-prefix level:
it retrieves successor-prefix candidates from the observed history for the
next item. Both memories contribute context-conditioned residuals that support
TIGER's autoregressive SID generation.

\subsection{Ablation Study}
We evaluate three core architectural dimensions of HCTM on \emph{Toys}: component contributions, context-conditioned gating, and memory placement.
Table~\ref{tab:ablation-results} summarizes the test-set $\mathrm{NDCG}@10$ results.
Here, Item and Prefix denote Item-Internal Token Memory and Prefix-Conditioned Transition Memory, respectively; in assignment variants, the order denotes encoder/decoder placement.
Assignment variants use context-conditioned gates; Constant fixes gating coefficients to ones.

\begin{wraptable}[21]{r}{0.46\linewidth}
\centering
\caption{Ablation study on \emph{Toys}.}
\label{tab:ablation-results}
\input{table/ablation_results.tex}
\end{wraptable}

\textbf{Both memory components contribute to the full model.}
The unified HCTM configuration achieves the highest NDCG@10 among the component variants.
Prefix memory accounts for most of the gain. Adding Item memory to Prefix-only yields a smaller further improvement, so the component ablation is consistent with complementary contributions but does not by itself establish them.

\textbf{Context-conditioned gating improves evidence fusion.}
Replacing the adaptive gates with constant unit residuals lowers $\mathrm{NDCG}@10$ from 0.040431 to 0.038962, indicating that state-dependent modulation is more effective than uniform injection.

\textbf{Structure-aligned assignment gives the best result.}
The intended Item/Prefix assignment achieves the highest $\mathrm{NDCG}@10$, while both same-type assignments are lower.
The inverted Prefix/Item variant is competitive, so the ablation supports Item/Prefix as the best observed configuration but does not show that inversion is uniformly harmful.

%% file: table/ablation_results.tex
\setlength{\tabcolsep}{4pt}
\begin{tabular}{@{}llr@{}}
\toprule
\textbf{Setting} & \textbf{Variant} & \textbf{NDCG@10} \\
\midrule
\multicolumn{3}{@{}l}{\textit{Full}} \\
\rowcolor{recengramblue}
 & HCTM (Item/Prefix) & 0.040431 \\
\midrule
\multicolumn{3}{@{}l}{\textit{Components}} \\
 & TIGER & 0.032657 \\
 & Item only & 0.033105 \\
 & Prefix only & \underline{0.039444} \\
\midrule
\multicolumn{3}{@{}l}{\textit{Gating}} \\
 & Constant & 0.038962 \\
\midrule
\multicolumn{3}{@{}l}{\textit{Assignment}} \\
 & Item/Item & 0.034481 \\
 & Prefix/Item & 0.038165 \\
 & Prefix/Prefix & 0.036871 \\
\bottomrule
\end{tabular}

%% file: content/6.analysis.tex
\section{Analysis}
\label{sec:analysis}

\subsection{Where Does Explicit Memory Help?}
\label{sec:analysis-utilization}

\begin{figure}[t]
    \vspace{-6pt}
    \centering
    \includegraphics[width=0.8\linewidth]{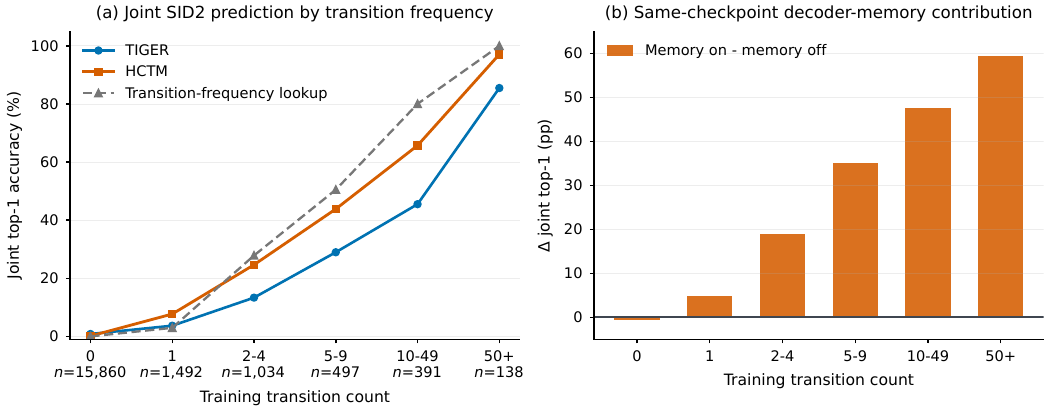}
    \caption{Transition-frequency utilization analysis on \emph{Toys}. (a) Teacher-forced joint top-1 accuracy over the target SID prefix ($s_{*,1}, s_{*,2}$), stratified by the training frequency of the exact source-to-target prefix transition. (b) Paired performance shifts resulting from zeroing out decoder transition-memory hooks on the identical HCTM checkpoint.}
    \label{fig:pattern-utilization}
    \vspace{-12pt}
\end{figure}

To determine which interaction regimes benefit most from explicit memory, we evaluate teacher-forced joint top-1 prefix accuracy ($s_{*,1}, s_{*,2}$) stratified by training transition frequency (Figure~\ref{fig:pattern-utilization}a).
Across frequency bins, HCTM outperforms TIGER on all seen-transition bins, and zeroing out decoder transition-memory hooks isolates a marginal contribution that increases monotonically with training transition frequency (Figure~\ref{fig:pattern-utilization}).

\paragraph{Explicit memory yields monotonically increasing gains with pattern frequency.}
While memory incurs a negligible performance penalty on unseen transitions, its benefits scale monotonically with transition frequency, delivering substantial gains on frequent patterns.
In aggregate, the dramatic improvements on observed transitions far outweigh the slight unseen degradation.
This empirical trend resolves the under-utilization of recurrent transitions identified in Figure~\ref{fig:transition-utilization}, validating that explicit priors reliably boost high-confidence continuations without sacrificing generalizability.

\subsection{Can Explicit Memory Accelerate Convergence?}
\label{sec:analysis-convergence}

\begin{figure}[t]
    \vspace{-18pt}
    \centering
    \includegraphics[width=0.8\linewidth]{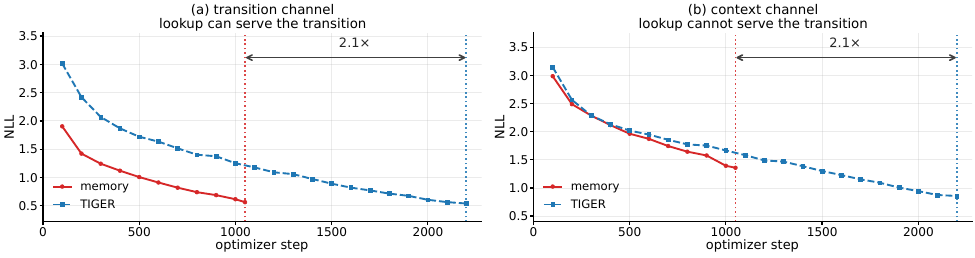}
    \caption{Teacher-forced NLL trajectories on \emph{Toys} across memory-hit and memory-miss channels.
    Dotted verticals denote the early-stopping steps; arrows indicate the convergence speedup ratio.}
    \label{fig:convergence}
    \vspace{-18pt}
\end{figure}

We hypothesize that explicit lookup of recurrent transitions alleviates the parameter-fitting burden on dense attention, freeing capacity for contextual inference.
We track teacher-forced NLL at checkpoints on fixed \emph{memory-hit} and \emph{memory-miss} training slices (Appendix~\ref{app:convergence-protocol}).

\paragraph{Explicit retrieval bypasses parametric warm-up.}
On the memory-hit channel (Figure~\ref{fig:convergence}a), HCTM exhibits an immediate initial loss drop, maintaining a persistent performance margin over TIGER from step 0.
The retrieval lets HCTM reach TIGER's final loss in roughly a quarter of the steps, a $2.1\times$ speedup to early stopping.

\paragraph{Capacity offloading promotes generalization.}
Crucially, on the memory-miss channel (Figure~\ref{fig:convergence}b) where memory supplies no direct pattern priors, the two trajectories align initially but visibly diverge, with HCTM descending at a consistently steeper slope.
Pre-indexing recurrent transitions frees parametric bandwidth, enhancing inductive capacity on novel contexts.

%% file: content/7.related_work.tex
\section{Related Work}

\paragraph{SID-Based Generative Recommendation.}
Generative recommendation models items as sequences of Semantic Tokens, generating target items code-by-code via auto-regressive decoding~\citep{rajput2023tiger}.
Subsequent efforts have focused either on learning better item tokenizers via collaborative and semantic regularization~\citep{letter2024} or refining structural decoding through prefix- and trie-constrained policies~\citep{zhou2025onerec,deng2025onerec,ma2025grace,xu2026trie}.
While these paradigms enhance token representations and generation constraints, they leave the generator without an explicit mechanism to retrieve recurrent patterns from SID histories.
HCTM keeps the representation and training objective intact, directly innovating the internal information-access pathway within the generator backbone.

\paragraph{Memory-Augmented Sequence Modeling and Recommendation.}
Conditional-memory architectures augment dense Transformers with sparse lookup channels, spanning product-key memories~\citep{lample2019large,rae2016scaling}, embedding stores~\citep{liu2026scaling,sadhukhan2026stem}, and $n$-gram-indexed modules~\citep{cheng2026engram,zhou2026tensorizing,zheng2026lngram}.
Although providing retrieval capacity, these generic architectures apply flat token-level indexing that neglects the compositional roles of SIDs.
Separately, memory-based recommendation frameworks use external or dynamic tables to capture long-term user interests and evolving behavioral profiles~\citep{pi2019practice,pi2020search,wang2025leveraging,chen2025memory,qian2026loopmemgr,liu2026collaborative}.
These methods prioritize user-level behavioral history rather than directly exploiting the intrinsic syntax and transition structures of SIDs.

%% file: content/8.conclusion.tex
\section{Conclusion}
In this paper, we address the structure--memory mismatch in SID-based generative recommendation by proposing HCTM, a memory framework.
By decoupling item-internal token memory on the encoder from prefix-conditioned transition memory on the decoder, HCTM provides structural priors via context-conditioned residual gates, letting dense Transformers focus on contextual disambiguation.
Empirical evaluations demonstrate that HCTM consistently boosts ranking metrics, delivers monotonically increasing benefits on frequent transitions, and accelerates convergence.

%% file: content/appendix.tex
\appendix

\section{Dataset Statistics}
\label{app:dataset-statistics}

We use the chronological \texttt{training}, \texttt{evaluation} (validation),
and \texttt{testing} partitions materialized by the GRID preprocessing pipeline. Each
partition contains one sequence record per user, and we use these artifacts
without creating a new split or shuffling interactions across partitions.
Table~\ref{tab:dataset-statistics} reports the dataset statistics. ``Users''
is the number of distinct users in the training partition; because each split
has one sequence record per user, this is also the number of training records.
``Items'' is the number of distinct item IDs in the union of all three
partitions. ``Train interactions'' is the total number of item IDs in the
training sequences before model-side truncation. The mean length is the
training interaction count divided by the number of users.

\begin{table}[H]
\centering
\small
\caption{Statistics of the materialized GRID partitions. Interaction counts
and mean sequence lengths refer to the training partition before model-side
sequence truncation.}
\label{tab:dataset-statistics}
\begin{tabular}{lrrrr}
\toprule
Dataset & Users & Items & Train interactions & Mean length \\
\midrule
Beauty & 22,363 & 12,101 & 153,776 & 6.88 \\
Sports & 35,598 & 18,357 & 225,141 & 6.32 \\
Toys & 19,412 & 11,924 & 128,773 & 6.63 \\
\bottomrule
\end{tabular}
\end{table}

\section{Metric Definitions}
\label{app:metric-definitions}

For direct-item recommenders, the item catalog is scored directly. For TIGER
and its architecture-side memory methods, beam search generates SID
candidates, which are ranked by their sequence likelihood. The reported
configuration uses beam width 50. We compute ranking metrics against the
held-out target item in this ranked list.

Let $r_u$ be the rank of the held-out target for test example $u$, with
$r_u=\infty$ when the target is absent from the generated list. We use
\begin{equation}
\begin{aligned}
\mathrm{HR}@K = \frac{1}{|\mathcal{U}|}
\sum_{u\in\mathcal{U}}\mathbf{1}[r_u\le K],
\\
\mathrm{NDCG}@K = \frac{1}{|\mathcal{U}|}
\sum_{u\in\mathcal{U}}
\frac{\mathbf{1}[r_u\le K]}{\log_2(r_u+1)}.
\\
\mathrm{MRR}@K = \frac{1}{|\mathcal{U}|}
\sum_{u\in\mathcal{U}}
\frac{\mathbf{1}[r_u\le K]}{r_u}.
\end{aligned}
\end{equation}

\paragraph{HR@$K$.}
HR@$K$ is the fraction of test examples for which the held-out target item
appears anywhere in the top-$K$ list. A higher value means that the recommender
successfully retrieves the correct item for more users, but HR@$K$ does not
distinguish among positions within the top-$K$ list.

\paragraph{NDCG@$K$.}
NDCG@$K$ also measures whether the target is retrieved, while assigning more
weight to higher-ranked positions through the logarithmic discount. A higher
value therefore means that the correct item is both retrieved more often and,
on average, placed closer to the top of the recommendation list. Each test
example has one held-out relevant item, so its ideal DCG is 1; the expression
above is therefore already normalized by the ideal ranking.

\paragraph{MRR@$K$.}
MRR@$K$ averages the reciprocal rank of the target when it appears within the
top-$K$ list. A higher value means that successful predictions tend to place the
correct item near rank 1; predictions with the target outside the cutoff
contribute zero.

\section{Baseline Descriptions}
\label{app:baseline-details}

\paragraph{Traditional methods.}
These sequential recommenders use a user's recent item sequence to build a
representation of preference and predict the next item directly from the item
catalog. They differ in how they summarize the sequence: convolutional
patterns, recurrent state, or self-attention over the history.
{\setlength{\leftmargini}{1.25em}
\begin{itemize}
\item \textbf{Caser}~\citep{tang2018caser} embeds the recent interaction
sequence across time and latent dimensions, then applies convolutional filters
to detect local sequence patterns. Its representation combines these patterns
with broader user preferences for catalog-item scoring.
\item \textbf{GRU4Rec}~\citep{hidasi2016gru4rec} processes a session in order
with gated recurrent units. Its hidden state summarizes the items observed so
far and supports next-item ranking, making it a recurrent alternative for
short interaction histories.
\item \textbf{SASRec}~\citep{kang2018sasrec} uses causal self-attention to
select relevant items from the preceding history when forming a prediction
state. This lets the model represent both nearby transitions and longer-range
dependencies without compressing the whole history into one recurrent state.
\end{itemize}
}

\paragraph{Generative baselines.}
Unlike direct-item recommenders, these methods predict through a generated
item representation. TIGER generates a sequence of SID codes and
constrains decoding to valid catalog items; the main comparison also includes
additional generative baselines.
{\setlength{\leftmargini}{1.25em}
\begin{itemize}
\item \textbf{LETTER} (a LEarnable Tokenizer for generaTivE
Recommendation)~\citep{letter2024} treats item tokenization as a learnable
component of generative recommendation. It uses RQ-VAE for hierarchical
semantic regularization, a contrastive alignment loss to transfer
collaborative-filtering signals into the tokenizer, and a diversity loss to
reduce code-assignment and item-generation bias. LETTER can be instantiated on
different generative recommender backbones and adds a ranking-guided generation
loss to improve ranking performance. We compare against its reported NDCG, HR,
and MRR results.
\item \textbf{OneRec}~\citep{zhou2025onerec} replaces the decoder
feed-forward network with a sparse top-2 mixture-of-experts layer. In our
controlled reproduction, it retains the GRID encoder--decoder backbone,
SIDs, history length, and next-4 SID generation protocol.
\item \textbf{TIGER}~\citep{rajput2023tiger} represents each item with a
SID code sequence and uses a Transformer encoder--decoder to predict
the next item's codes autoregressively from the interaction history. At test
time, beam search is constrained to valid catalog items.
\end{itemize}
}

\paragraph{Architecture-side memory methods.}
Both methods add conditional retrieval to the TIGER backbone. DeepSeek-Engram serves
as a generic adjacent-token memory control; HCTM instead aligns each
retrieval pathway with the hierarchy of SIDs and with the distinction
between representing history and generating the next item.
{\setlength{\leftmargini}{1.25em}
\begin{itemize}
\item \textbf{DeepSeek-Engram}~\citep{cheng2026engram} adapts Engram-style
conditional n-gram lookup to Semantic Tokens. In our control, adjacent token
pairs provide the lookup keys in both encoder and decoder streams, including
pairs that cross Semantic-Item boundaries. Appendix~\ref{app:fusion-configuration}
gives the generic local-adjacency control and fusion details.
\item \textbf{HCTM} is the proposed structure-aligned architecture. Its
encoder Item-Internal Token Memory retrieves recurring within-item token
patterns from the observed history. Its decoder Prefix-Conditioned Transition
Memory retrieves likely successor prefixes for next-item generation. The
separate pathways make the lookup key reflect both the SID structure
and the role of the current prediction state.
\end{itemize}
}

\section{Implementation Details}
\label{app:implementation-details}

\subsection{Address Construction and Tables}
\label{app:address-construction}

The encoder Item-Internal Token Memory uses a hashed bigram table with 4,096
rows. For a Semantic Token $c_t$ at level $\ell$, the level-offset ID is
$z_t=c_t+256\ell$. For a bigram ending at position $t$, hashing starts at
$h_0=17$ and applies
$h_{r+1}=(1{,}000{,}003h_r+z_{t-r}+97(r+1))\bmod 4{,}096$ for $r=0,1$.
Addresses are valid only for adjacent Semantic Tokens belonging to the same
Semantic Item. The lookup is applied after the first and last encoder blocks.

The coarse decoder index is compiled from the training partition only. Its
source key is the first two codes $(c_1,c_2)$ of the latest complete visible
history item. For each source key, the index stores at most eight successor
prefixes ordered by training frequency; this candidate support is fixed
after index construction. Each retrieved slot has a learnable score
initialized to the log of its training successor probability, and a softmax
over valid slots produces the mixture weights. Candidate values are read
from separate learned embedding tables for the first and second SID levels,
indexed by the candidate SID codes rather than by slot identity or decoder
output-projection rows. The resulting level-specific residuals are modulated
by context-conditioned gates and added after the first and last decoder
blocks.

\subsection{Fusion Configuration}
\label{app:fusion-configuration}

Table~\ref{tab:memory-hyperparameters} summarizes the memory-branch
configuration at the level needed to distinguish the compared methods. The two
retained branches use context-conditioned gated residual injection.

\begin{table}[H]
\centering
\footnotesize
\caption{Summary of memory branches and lookup inputs.}
\label{tab:memory-hyperparameters}
\begin{tabular}{@{}p{0.20\linewidth}p{0.30\linewidth}p{0.24\linewidth}p{0.16\linewidth}@{}}
\toprule
Branch & Role & Lookup key & Source \\
\midrule
Item-Internal Token Memory & Within-item history patterns & Adjacent token pair & Train history \\
Prefix-Conditioned Transition Memory & Successor-prefix evidence & Latest complete item prefix & Train history \\
DeepSeek-Engram & Generic local adjacency control & Adjacent token pair & Generic control \\
\bottomrule
\end{tabular}
\end{table}

\subsection{Causal Inputs and Training Objective}
\label{app:causal-inputs-training}

The encoder processes the serialized observed history
$\mathcal{H}_{u,<t}$, and its Item-Internal Token Memory is queried only from
Semantic-Token patterns inside those visible items. The decoder receives the
encoder representation together with the prefix already available for the
target Semantic Item. Its Prefix-Conditioned Transition Memory is addressed
by the most recent complete history-item prefix, which is available during
both training and autoregressive inference. Thus, each lookup uses only
information available when the corresponding prediction is made.

All branches are optimized end-to-end with the factorized next-token
cross-entropy objective from the problem setup,
\[
\mathcal{L}_{\mathrm{CE}}
 = -\sum_t\sum_{\ell=1}^{4}
 \log p_{\theta}\!\left(s_{t,\ell}\mid
 \mathcal{H}_{u,<t},s_{t,<\ell}\right).
\]

\clearpage
\subsection{Training and Evaluation}
\label{app:training-evaluation}

Table~\ref{tab:training-hyperparameters} summarizes the canonical training
and evaluation configuration. All variants use the backbone's autoregressive
cross-entropy objective.

\begin{table}[H]
\centering
\small
\caption{Summary of canonical training and evaluation settings.}
\label{tab:training-hyperparameters}
\begin{tabular}{@{}p{0.43\linewidth}p{0.51\linewidth}@{}}
\toprule
Parameter & Value \\
\midrule
Backbone & 4-layer T5 encoder--decoder ($d_{\mathrm{model}}=128$, $6$ heads, $d_{\mathrm{ff}}=1024$) \\
SID levels & $4$ \\
Random seed & $42$ \\
Optimizer & Adam, $\mathrm{lr}=10^{-3}$, weight decay $10^{-4}$ \\
Effective training batch & $4{,}096$ \\
Maximum sequence length & $120$ \\
Checkpoint selection & Validation NDCG@10 \\
Test decoding & Beam width $50$ \\
Test cutoffs & $5,10$ \\
\bottomrule
\end{tabular}
\end{table}

Validation is used only for checkpoint selection; all reported method
comparisons use the held-out test set. TIGER-based methods rank generated
SID candidates by sequence likelihood.

\clearpage

\section{Additional Test-Set Metrics}
\label{app:full-test-metrics}

Table~\ref{tab:full-test-metrics} reports test NDCG, HR, and MRR values at
cutoffs 5 and 10 for all evaluated methods. Table~\ref{tab:main-results}
reports the corresponding NDCG@10 and HR@10 columns.

\begin{table}[H]
\centering
\small
\caption{Additional test-set metrics for the main comparison.
$^{*}$ denotes $p<0.05$ against TIGER.}
\label{tab:full-test-metrics}
\input{table/full_test_metrics.tex}
\end{table}

\noindent\footnotesize
Beauty TIGER values are from the historical 5090 baseline run. Sports and Toys
TIGER values and all HCTM values use the registered test-only evaluations.

\clearpage

\section{Efficiency and Complexity}
\label{app:parameter-lookup-cost}

HCTM has 13,761,211 trainable parameters versus 13,128,064 for the TIGER
backbone; the additional parameters come from the token and transition-memory
readouts. Table~\ref{tab:efficiency-results} reports a controlled single-GPU
micro-benchmark on one RTX 4090. Both models use the same Toys inputs, batch size
and training/inference code paths; the measurements use five warm-up steps,
twenty measured training steps, and four test batches. Training throughput counts
non-padding SID tokens per second, while test throughput measures the
generation path used without labels.

\begin{table}[H]
\centering
\small
\caption{Single-GPU efficiency micro-benchmark. Parameters are trainable
parameters. Train throughput is measured in non-padding tokens/s and test
throughput in generated recommendation samples/s. Peak train GB is allocated
GPU memory during training. The measured training batches contained 14,112
tokens for TIGER and 14,400 for HCTM because sequence expansion is
data-dependent.}
\label{tab:efficiency-results}
\input{table/efficiency_results.tex}
\end{table}

Relative to TIGER, HCTM uses 4.8\% more trainable parameters, 7.8\% lower
training token throughput, and 8.6\% lower test generation throughput. Training
peak memory increases from 5.21 to 5.56 GiB, while inference peak memory is
essentially unchanged (1.811 versus 1.814 GiB). This micro-benchmark isolates
architectural overhead.

Memory reads use hash or indexed lookup and mix a small candidate set. For $Q$
transition queries, hidden dimension $d$, and $K$ retrieved candidates, this lookup and mixing costs $O(QKd)$; hashed token-table
reads cost $O(Qd)$. This does not change the Transformer's quadratic
self-attention dependence on sequence length. During beam decoding, decoder
lookup work scales with the number of active beams.

\clearpage

\section{Protocol for the Convergence Experiment}
\label{app:convergence-protocol}

The two runs compared in Section~\ref{sec:analysis-convergence} share their
seed, data order, optimiser, micro-batch composition, and four-GPU
data-parallel setup; they differ only in whether the two memory pathways are
present, and both are trained on Toys with the four-level SID and the
same training-index lookup as the main model.

Evaluation uses a fixed bank of $1{,}953$ teacher-forced training subsequences
taken from the first four batches of the training loader, which correspond to
$1{,}613$ distinct inputs once the collate function has expanded some rows into
repeated subsequences. Every saved checkpoint, one per $100$ optimiser steps,
is scored on the same bank, and each subsequence is attributed to a channel by
its lookup: the \emph{transition channel} holds the $865$ subsequences whose
target pair appears among the recorded successors of their source key,
and the \emph{context channel} the $1{,}088$ where it does not. The reported
quantity is the teacher-forced NLL of the complete target Semantic Item,
averaged over the subsequences of a channel.

The two runs also stop at different points under the shared early-stopping
rule, which monitors validation $\mathrm{NDCG}@10$ with a patience of $10$
evaluations: the memory run stops at step $1{,}050$ and the TIGER run at
$2{,}200$. Comparisons above are made at equal step counts, and the whole
experiment uses a single seed.

\clearpage

\section{Supplementary Experiments}
\label{app:supplementary-experiments}

This section collects diagnostic analyses that use training-split statistics
and test-set evaluation where ranking metrics are reported. These analyses
characterize the structural signal available in the data; they are not
trained-model ablations.

\subsection{Protocols for the Diagnostic Analyses}
\label{app:analysis-protocols}

This subsection documents the four analyses of
Section~\ref{sec:motivation-reuse} and the paragraphs that follow it. All four
use training-split statistics; analyses that report ranking metrics are
evaluated on the testing split, and validation data is not used. The first,
second, and fourth analyses are computed from training counts alone, and the
third additionally reads next-token distributions from the TIGER checkpoint
used for the main comparison; no model is trained for any of the four.
Ranking metrics use the cutoffs $[1,5,10,20,50]$.

\paragraph{Pattern frequency concentration (Figure~\ref{fig:pattern-frequency-concentration}, Table~\ref{tab:pattern-concentration}).}
Patterns are formed from the three leading SID levels, excluding the
collision suffix. For every item occurrence in a training sequence we count two
hierarchy-specific adjacent bigrams, $(c_1,c_2)$ and $(c_2,c_3)$, and for every
adjacent pair of items we count one inter-item transition whose source is
$(c_1,c_2)$ of the preceding item and whose target is $(c_1,c_2,c_3)$ of the
next item, so counts accumulate over item occurrences in the training
sequences. For a family with $T$ distinct pattern types we sort the types by
descending count and report the fraction of all occurrences covered by the
$\lceil fT\rceil$ most frequent types for
$f\in\{0.1\%,1\%,5\%,10\%\}$; a uniform distribution over types assigns
coverage $f$. The main text illustrates this analysis on Toys, and
Table~\ref{tab:pattern-concentration} reports all three datasets.

\paragraph{Strict transition lookup (Figure~\ref{fig:pattern-rule-vs-tiger}).}
The lookup is a token-autoregressive frequency model with no learned
parameters. Its source key is the complete three-code SID of the latest
visible history item, and the next item's SID is generated one token at
a time, where the score of a candidate token is the number of training
transitions in which that token follows both the source key and the target
tokens already generated. We use beam width $50$ and no additive smoothing, and
we retain only hypotheses whose generated prefix is a prefix of at least one
catalog SID. Ties are broken by higher conditional count, then lower
token ID, then lower SID tuple. The generated SID is resolved
to a catalog item and ranked against all catalog items.

\paragraph{Repeated-transition utilization (Figure~\ref{fig:transition-utilization}, Table~\ref{tab:transition-utilization-3ds}).}
For every adjacent pair of items in a test sequence we take the source prefix
$(c_1,c_2)$ of the preceding item and the target prefix $(c_1,c_2)$ of the
following item, and we group the pair by the number of times that exact
source--target transition occurs in the training split, using the bins $0$,
$1$, $2$--$4$, $5$--$9$, $10$--$49$, and $50{+}$. The model quantity is a
teacher-forced joint top-1 accuracy: the ground-truth context up to and
including the preceding item is given, no beam search is used, and the pair
counts as correct only if the argmax of the first-level distribution and the
argmax of the second-level distribution both equal the target codes. The lookup
quantity uses training statistics only: candidates are the target prefixes
observed after the same source in training, ordered by training count with
lexicographic tie-breaking, and the pair counts as correct if the highest-ranked
candidate equals the target prefix. Appendix
Table~\ref{tab:transition-utilization-3ds} reports the per-bin values and bin
sizes for all three datasets.

\paragraph{Conditional ambiguity (Figure~\ref{fig:conditional-ambiguity}).}
Using training transitions only, we estimate the conditional distribution of
the next target given the complete three-code SID of the preceding
item, and we consider four target granularities: the first code $c_1$, the
prefix $(c_1,c_2)$, the three leading codes $(c_1,c_2,c_3)$, and the exact
catalog item. Each source pattern defines a distribution over targets obtained
by normalizing its training counts, and we average over source patterns with
occurrence weighting, so a source pattern contributes in proportion to the
number of training transitions that start from it.
Figure~\ref{fig:conditional-ambiguity} reports the probability mass of the most
likely target (top-1), the five most likely targets (top-5), and the ten most
likely targets (top-10).

\subsection{Pattern Frequency Concentration Across Datasets}
\label{app:pattern-concentration}

\begin{figure}[H]
    \centering
    \includegraphics[width=\linewidth]{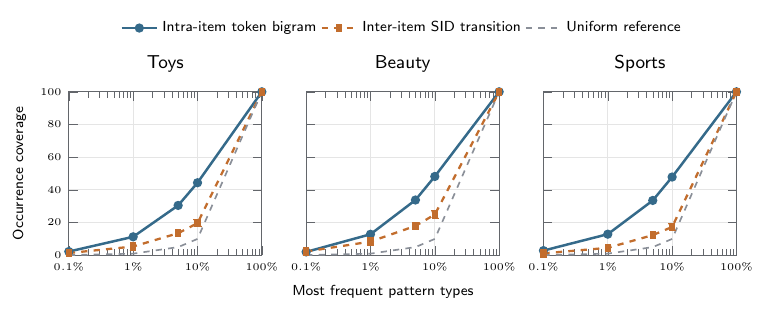}
    \caption{Occurrence coverage of frequency-ranked SID patterns on
    all three training splits. Curves follow the definition of
    Figure~\ref{fig:pattern-frequency-concentration}; the dashed gray line is
    the uniform reference.}
    \label{fig:pattern-frequency-concentration-3ds}
\end{figure}

Figure~\ref{fig:pattern-frequency-concentration-3ds} repeats the
frequency-concentration analysis of
Figure~\ref{fig:pattern-frequency-concentration} on all three training
splits, and Table~\ref{tab:pattern-concentration} lists the coverage values.
The qualitative profile is the same everywhere: intra-item bigrams are more
concentrated than inter-item transitions, and both are far from the uniform
reference. The most frequent $1\%$ of pattern types cover $11.31\%$,
$12.84\%$, and $12.91\%$ of intra-item bigram occurrences on Toys, Beauty,
and Sports, and $5.35\%$, $8.36\%$, and $4.55\%$ of inter-item transitions.

\begin{table}[H]
\centering
\small
\caption{Cumulative occurrence coverage of frequency-ranked SID
patterns in each training split, with occurrence (interaction) weighting.
``Types'' is the number of distinct pattern types.}
\label{tab:pattern-concentration}
\begin{tabular}{@{}llrrrrrr@{}}
\toprule
Dataset & Pattern family & Types & Occurrences & @0.1\% & @1\% & @5\% & @10\% \\
\midrule
Toys & Intra-item bigram & 12,255 & 257,546 & 2.28 & 11.31 & 30.50 & 44.37 \\
     & Inter-item transition & 97,641 & 109,361 & 1.37 & 5.35 & 13.50 & 19.65 \\
\addlinespace
Beauty & Intra-item bigram & 13,163 & 307,552 & 2.06 & 12.84 & 33.81 & 48.21 \\
       & Inter-item transition & 109,644 & 131,413 & 2.30 & 8.36 & 17.96 & 24.91 \\
\addlinespace
Sports & Intra-item bigram & 16,140 & 450,282 & 2.86 & 12.91 & 33.54 & 47.87 \\
       & Inter-item transition & 174,150 & 189,543 & 1.16 & 4.55 & 12.34 & 17.31 \\
\bottomrule
\end{tabular}
\end{table}

\subsection{Repeated-Transition Utilization Across Datasets}
\label{app:transition-utilization-3ds}

\begin{figure}[H]
    \centering
    \includegraphics[width=\linewidth]{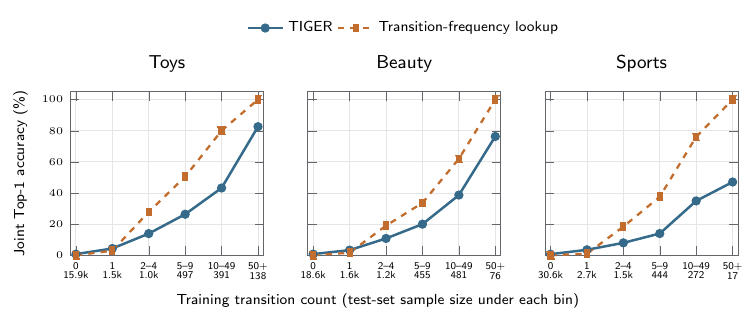}
    \caption{Joint top-1 accuracy of TIGER and of the source-conditioned
    transition-frequency lookup, grouped by the training transition count.
    Each panel repeats the analysis of
    Figure~\ref{fig:transition-utilization} on one dataset; the number under
    each bin is the number of test transitions in that bin.}
    \label{fig:transition-utilization-3ds}
\end{figure}

Figure~\ref{fig:transition-utilization-3ds} repeats the repeated-transition
analysis of Figure~\ref{fig:transition-utilization} on all three datasets, and
Table~\ref{tab:transition-utilization-3ds} lists the per-bin values together
with the number of test transitions in each bin. The qualitative pattern is
the same everywhere: the training-frequency lookup is weak for transitions
seen once or not at all, overtakes TIGER once a transition occurs at least
twice, and the gap widens with frequency. The magnitude of the gap differs by
dataset.

\begin{table}[H]
\centering
\small
\caption{Joint top-1 accuracy (\%) of TIGER and of the source-conditioned
transition-frequency lookup by training transition count. $n$ is the number of
test transitions in the bin.}
\label{tab:transition-utilization-3ds}
\begin{tabular}{@{}llrrrrrr@{}}
\toprule
Dataset & Method & 0 & 1 & 2--4 & 5--9 & 10--49 & 50+ \\
\midrule
Toys & $n$ & 15,860 & 1,492 & 1,034 & 497 & 391 & 138 \\
     & TIGER & 0.75 & 4.36 & 13.93 & 26.36 & 43.22 & 82.61 \\
     & Lookup & 0.00 & 2.95 & 27.85 & 50.50 & 80.05 & 100.00 \\
\addlinespace
Beauty & $n$ & 18,568 & 1,628 & 1,155 & 455 & 481 & 76 \\
       & TIGER & 0.76 & 3.32 & 10.82 & 20.00 & 38.67 & 76.32 \\
       & Lookup & 0.00 & 1.66 & 19.05 & 33.63 & 61.95 & 100.00 \\
\addlinespace
Sports & $n$ & 30,618 & 2,706 & 1,541 & 444 & 272 & 17 \\
       & TIGER & 0.70 & 3.51 & 7.98 & 13.96 & 34.93 & 47.06 \\
       & Lookup & 0.00 & 1.00 & 18.36 & 37.61 & 76.10 & 100.00 \\
\bottomrule
\end{tabular}
\end{table}

%% file: table/full_test_metrics.tex
\setlength{\tabcolsep}{4pt}
\begin{tabular}{lrrrrrr}
\toprule
\textbf{Method} & \textbf{NDCG@5} & \textbf{NDCG@10}
& \textbf{HR@5} & \textbf{HR@10}
& \textbf{MRR@5} & \textbf{MRR@10} \\
\midrule
\multicolumn{7}{c}{\textit{Amazon Beauty}} \\
\midrule
Caser      & 0.0026 & 0.0035 & 0.0041 & 0.0071 & 0.0021 & 0.0025 \\
GRU4Rec    & 0.0070 & 0.0102 & 0.0117 & 0.0218 & 0.0055 & 0.0068 \\
SASRec     & 0.0193 & 0.0283 & 0.0294 & 0.0539 & 0.0137 & 0.0169 \\
LETTER      & 0.0232 & 0.0306 & 0.0357 & 0.0551 & 0.0202 & 0.0224 \\
OneRec     & 0.0292 & 0.0363 & 0.0440 & 0.0658 & 0.0244 & 0.0273 \\
TIGER      & 0.0289 & 0.0355 & 0.0430 & 0.0638 & 0.0243 & 0.0270 \\
DeepSeek-Engram & 0.0245 & 0.0301 & 0.0357 & 0.0533 & 0.0209 & 0.0232 \\
\rowcolor{gray!10}
HCTM       & \textbf{0.0339}$^{*}$ & \textbf{0.0406}$^{*}$ & \textbf{0.0477}$^{*}$ & \textbf{0.0684}$^{*}$ & \textbf{0.0294}$^{*}$ & \textbf{0.0321}$^{*}$ \\
\midrule
\multicolumn{7}{c}{\textit{Amazon Sports}} \\
\midrule
Caser      & 0.0011 & 0.0016 & 0.0018 & 0.0036 & 0.0008 & 0.0011 \\
GRU4Rec    & 0.0047 & 0.0072 & 0.0074 & 0.0151 & 0.0039 & 0.0049 \\
SASRec     & 0.0102 & 0.0153 & 0.0163 & 0.0304 & 0.0078 & 0.0107 \\
LETTER      & 0.0133 & 0.0171 & 0.0205 & 0.0323 & 0.0116 & 0.0126 \\
OneRec     & 0.0155 & 0.0201 & 0.0238 & 0.0367 & 0.0128 & 0.0147 \\
TIGER      & 0.0153 & 0.0197 & 0.0233 & 0.0370 & 0.0128 & 0.0145 \\
DeepSeek-Engram & 0.0124 & 0.0164 & 0.0194 & 0.0318 & 0.0101 & 0.0118 \\
\rowcolor{gray!10}
HCTM       & \textbf{0.0182}$^{*}$ & \textbf{0.0220}$^{*}$ & \textbf{0.0260} & \textbf{0.0379} & \textbf{0.0156}$^{*}$ & \textbf{0.0172}$^{*}$ \\
\midrule
\multicolumn{7}{c}{\textit{Amazon Toys}} \\
\midrule
Caser      & 0.0008 & 0.0011 & 0.0014 & 0.0024 & 0.0006 & 0.0008 \\
GRU4Rec    & 0.0059 & 0.0080 & 0.0098 & 0.0165 & 0.0046 & 0.0055 \\
SASRec     & 0.0275 & 0.0353 & 0.0411 & 0.0619 & 0.0224 & 0.0248 \\
LETTER      & 0.0201 & 0.0257 & 0.0314 & 0.0488 & 0.0164 & 0.0199 \\
OneRec     & 0.0258 & 0.0320 & 0.0387 & 0.0577 & 0.0216 & 0.0241 \\
TIGER      & 0.0260 & 0.0327 & 0.0397 & 0.0605 & 0.0215 & 0.0242 \\
DeepSeek-Engram & 0.0263 & 0.0320 & 0.0381 & 0.0557 & 0.0225 & 0.0248 \\
\rowcolor{gray!10}
HCTM       & \textbf{0.0340}$^{*}$ & \textbf{0.0404}$^{*}$ & \textbf{0.0498}$^{*}$ & \textbf{0.0698}$^{*}$ & \textbf{0.0288}$^{*}$ & \textbf{0.0315}$^{*}$ \\
\bottomrule
\end{tabular}

%% file: table/efficiency_results.tex
\begin{tabular}{@{}l l r l r r r@{}}
\toprule
Backbone & Method & Params. & Memory branches & Train tok/s & Peak train GB & Test samples/s \\
\midrule
TIGER & Baseline & 13{,}128{,}064 & None & 167{,}821 & 5.21 & 744.5 \\
TIGER & HCTM & 13{,}761{,}211 & Both & 154{,}771 & 5.56 & 680.7 \\
\bottomrule
\end{tabular}